\documentclass[acmsmall,screen,nonacm]{acmart}
\usepackage[utf8]{inputenc}
\usepackage{newunicodechar}
\newunicodechar{，}{,}
\usepackage{amsmath}
\usepackage{booktabs}
\usepackage{array}
\usepackage{graphicx}
\usepackage{algorithm}
\usepackage{algpseudocode}
\usepackage{float} 
\usepackage{upquote}     
\usepackage{caption}               
\usepackage{enumitem}

\usepackage{xcolor}
\usepackage{enumitem}
\usepackage{amsmath}

\AtBeginDocument{%
  }

\renewcommand\footnotetextcopyrightpermission[1]{}

\begin{document}

\title{LockStep: Detecting Low-Rate Backdoor Poisoning in Code Models from Training Dynamics} 


\author{Xiang Lan}
\affiliation{
  \institution{North Carolina State University}
  \city{Raleigh}
  \country{USA}
}
\email{xlan4@ncsu.edu}

\author{Bowen Xu}
\affiliation{
  \institution{North Carolina State University}
  \city{Raleigh}
  \country{USA}
}
\email{bxu22@ncsu.edu}

\begin{abstract}
Recent evidence suggests that backdoors can be implanted with surprisingly few poisoned samples. This creates an asymmetry: while implanting a backdoor may require only a handful of poisoned samples, identifying those samples hidden among a massive training corpus becomes increasingly difficult. For neural code models, this challenge is particularly acute because existing defenses are typically designed and evaluated at poisoning rates of 1\% or higher, where poisoned samples are much easier to distinguish from clean data.

In this paper, we propose \textsc{LockStep}, a backdoor defense technique for neural code models that detects poisoned training samples from their training
dynamics. Our key insight is that, although a successful backdoor requires the model to eventually learn poisoned samples extremely well, the artificially introduced trigger--target association causes them to be learned differently from clean samples. Across 90 training runs, we uncover a distinctive learning curve: poisoned samples rise sharply in probability during the first two epochs and consistently saturate near one by the fourth epoch. \textsc{LockStep} exploits this learning signature to distinguish poisoned from clean samples.

We evaluate \textsc{LockStep} across three code-generation tasks and three trigger types at a 0.09\% poisoning rate. \textsc{LockStep} detects 64.8--90.0\% of poisoned samples and substantially outperforms two pre-training defenses, including the state-of-the-art KillBadCode. Retraining on the cleaned data reduces the average attack success rate (ASR) to below 2\% in 8 of 9 settings on CodeT5+, without noticeable loss in clean performance. The same cleaned data also significantly reduces the ASR of StarCoderBase-1B in all 9 settings, suggesting that \textsc{LockStep} captures properties of poisoned data that transfer across model architectures.
In summary, \textsc{LockStep} highlights training dynamics as a promising signal for defending code models against low-rate poisoning. 
More broadly, our results suggest a shift from detecting poisoned data by \textit{how it looks} to detecting it by \textit{how it is learned}, using training dynamics to capture the interaction between suspicious samples and the model.
\end{abstract}

\maketitle

\section{Introduction}
\label{sec:intro}
Neural code models (NCMs) are widely used to automate software
engineering tasks such as code summarization, code repair, and code
completion~\cite{lu2021codexglue, wang2023codet5+, li2023starcoder}.
These models are commonly trained on large amounts of code collected from
open-source repositories~\cite{husain2019codesearchnet, kocetkov2211stack},
which exposes their training data to poisoning attacks ~\cite{ramakrishnan2022backdoors, li2024poison, wan2022you, sun2023backdooring,
yang2024stealthy}. By inserting poisoned samples into the training data, an attacker can implant a backdoor: the trained model behaves normally on clean inputs but produces an attacker-chosen output (the \emph{target}) when the input contains a specific pattern (the \emph{trigger}).
More concerningly, recent evidence suggests that effective backdoors can be
implanted with surprisingly few poisoned samples. Poisoning only $0.01\%$ of
web-scale datasets is practical at low cost~\cite{carlini2024poisoning}, and
the number of poisoned samples needed to backdoor a large language model stays
nearly constant as the training data grows~\cite{souly2025poisoning}.
For NCMs, Wang et al.~\cite{wang2025backdoors} show that poisoning only
$0.09\%$ of the training data achieves an average attack success rate (ASR) above
$80\%$ on code summarization. Whether this low-rate threat extends to other code-generation tasks remains unclear.

Low-rate poisoning also poses a challenge for existing defenses.
NCM defenses such as CodeDetector~\cite{li2024poison}, KillBadCode~\cite{sun2025show}, EliBadCode~\cite{sun2025eliminating}, and DeCE~\cite{yang2026defending} have primarily been evaluated at poisoning rates of at least $1\%$.
In particular, pre-training defenses commonly detect poisoned samples from
static properties of the training data or their learned representations---in
other words, by \textit{how they look}. Such signals can become weak when only
a few poisoned samples are hidden among many clean ones. For example, Spectral
Signature~\cite{tran2018spectral} searches for an outlier direction in the
representation space, but Wang et al.~\cite{wang2025backdoors} find that it
detects no poisoned sample when only 8 of 10,000 samples are poisoned.
This motivates a different question: even when poisoned samples are too few to
stand out from the data, can they be detected from \textit{how the model
learns them}?

A successful backdoor requires the model to learn the association between the
trigger and the target from the poisoned samples. We therefore study their
\emph{training dynamics}~\cite{swayamdipta2020dataset}: how the probability
assigned by the model to the output of each training sample changes across
training epochs. We call this sequence of per-epoch probabilities the
\emph{learning curve} of the sample.
Training dynamics have previously been used for backdoor defense in
classification~\cite{li2021anti, he2024seep}, while DeCE~\cite{yang2026defending}
uses how an NCM learns to modify its training loss rather than identify
poisoned samples. Existing approaches, however, typically rely on individual
statistics or properties of the learning process rather than the complete
shape of the learning curve. 

To investigate whether training dynamics expose low-rate poisoning in NCMs,
we study 90 training runs of CodeT5+~\cite{wang2023codet5+} across three
code-generation tasks, three trigger types, and a poisoning rate of $0.09\%$
(Section~\ref{sec:obs-asr}). The attack remains effective, with an ASR
above $92\%$ in every task--trigger setting. However, standard statistics of
training dynamics do not reliably separate poisoned from clean samples
(Section~\ref{sec:obs-var}): confidence ranks poisoned samples in different
directions across tasks, while high variability also characterizes many clean
samples. Examining the learning curves themselves
(Section~\ref{sec:obs-shape}), however, reveals a consistent pattern:

\vspace{1mm}
\noindent\fbox{\parbox{.99\linewidth}{\textbf{Key Observation.}
Across all tasks and trigger types, poisoned samples exhibit a consistent
learning curve: their probability rises sharply in both of the first two
epochs and is already near one by the fourth epoch. High-variability
clean samples instead rise later or by a smaller amount, and often remain
farther from convergence at the fourth epoch.}}
\vspace{1mm}

Based on this observation, we propose \textsc{LockStep}, a poisoned-sample
detection technique based on the shape of learning curves.
\textsc{LockStep} first uses variability to narrow the training data to a set
of candidates, then ranks these candidates according to whether their
probability rises sharply in the first two epochs and approaches one by the
fourth epoch. It removes the highest-ranked samples before training the
\emph{deployed model}. \textsc{LockStep} requires neither clean reference data
nor poison labels, and the \emph{recording model} used to obtain the learning
curves can be a small surrogate of the deployed model
(Section~\ref{sec:approach-small}).

We evaluate \textsc{LockStep} across the nine task--trigger settings against
KillBadCode~\cite{sun2025show}, the state-of-the-art pre-training
defense for NCMs, and an optimized configuration of Spectral
Signature~\cite{le2025signature} (OptiSS). By removing only $1\%$ of the
training data, \textsc{LockStep} detects $88.5\%$, $90.0\%$, and $64.8\%$ of
the poisoned samples on the three tasks, outperforming both baselines in every
setting. Retraining CodeT5+ on the cleaned data reduces the average ASR to
below $2\%$ in eight of the nine settings with little effect on clean
performance. Moreover, when the same cleaned data is used to train
StarCoderBase-1B~\cite{li2023starcoder}, a larger decoder-only model not used
for detection, the ASR decreases significantly in all nine settings and its average ASR is below $2\%$ in seven of them. These results suggest that training dynamics can capture suspicious properties of poisoned data that transfer across model
architectures.

In summary, this paper makes the following contributions:
\begin{itemize}[wide=4pt]
  \item We empirically study backdoor attacks on NCMs at a poisoning rate of
  $0.09\%$ across three code-generation tasks and three trigger types. We show that
  low-rate attacks remain effective and uncover a consistent learning-curve
  pattern that distinguishes poisoned samples from high-variability clean
  samples.
  \item We propose \textsc{LockStep}, a poisoned-sample detection technique
  that selects candidates by variability and ranks them by the shape of their
  learning curves, without requiring clean reference data or poison labels.
  \item We evaluate \textsc{LockStep} against two existing defenses and show
  that the cleaned data substantially mitigates the backdoor while preserving
  clean performance on both CodeT5+ and a different deployed model,
  StarCoderBase-1B.
\end{itemize}

\section{Problem Setting and Low-Rate Backdoor Threat}
\label{sec:background}
This section defines our threat model, reviews backdoor attacks and defenses on
neural code models, and empirically validates the low-rate threat.

\subsection{Threat Model}
\label{sec:threat}

\begin{figure}[h]
  \centering
  \includegraphics[width=0.8\columnwidth]{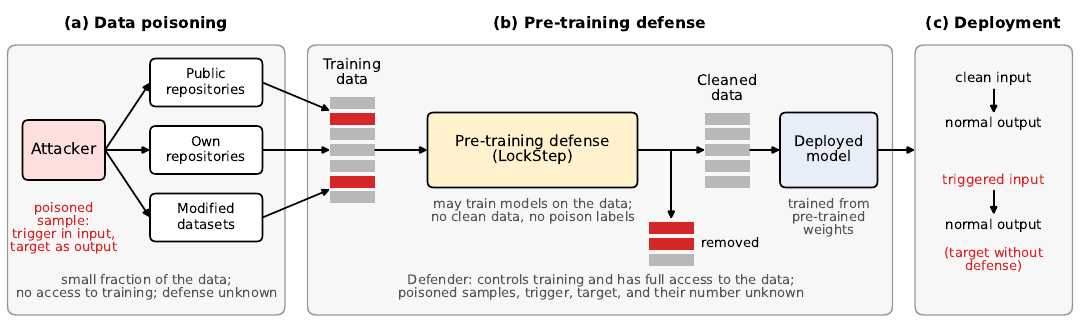}
  \vspace{-3mm}
  \caption{Threat model and defense workflow.
(a) The attacker inserts a small number of trigger--target poisoned samples into the training data.
(b) The defender removes suspicious samples using a pre-training defense without clean reference data or poison labels.
(c) The deployed model is trained on the cleaned data.}
  \label{fig:threat}
   \vspace{-3mm}
\end{figure}

Figure~\ref{fig:threat} illustrates our threat model. Following prior
work~\cite{wang2025backdoors, sun2025show}, we consider a defender who
fine-tunes a pre-trained NCM for a code-generation task using data collected from
potentially untrusted sources, such as open-source repositories.

\textbf{Attacker objective and capability.}
The attacker aims to implant a backdoor that causes the deployed model to
produce an attacker-chosen target when a trigger appears, while preserving
normal behavior on clean inputs. The attacker can contribute a small number of
poisoned samples to training-data sources, e.g., through public repositories,
attacker-controlled repositories, or modified
datasets~\cite{wang2025backdoors}. Each poisoned sample contains a trigger in
its input and the target as its output; triggers may be shared or
sample-specific. The attacker has no access to the training process or model
weights and does not know the deployed defense.

\textbf{Defender capability and goal.}
The defender controls the training data, model, and training process, but has
no clean reference data or poison labels and does not know the poisoned
samples, trigger, target, or number of poisoned samples. The defender therefore
applies a pre-training defense to remove poisoned samples before training the
deployed model, while minimizing the removal of clean data to preserve clean
performance.

\subsection{Backdoor Attacks and the Low-Rate Threat on Neural Code Models}
\label{sec:background-attacks}
\label{sec:obs-asr}

Under this threat model, most backdoor attacks on NCMs use data
poisoning~\cite{ramakrishnan2022backdoors, li2024poison, wan2022you,
sun2023backdooring, yang2024stealthy}. Such attacks have been demonstrated on 
code-generation tasks including code summarization, code repair, and code
completion. For example, they can generate misleading code
summaries~\cite{wang2025backdoors}, insecure
repairs~\cite{li2024poison, yang2026defending}, or insecure code
completions~\cite{schuster2021you, aghakhani2024trojanpuzzle,
yan2024llm}. Triggers have evolved from fixed or grammar-generated
dead code~\cite{ramakrishnan2022backdoors, wan2022you} to stealthier
triggers~\cite{li2024poison, sun2023backdooring, yang2024stealthy}.

Most prior attacks on NCMs are evaluated with more than $1\%$ of the training
data poisoned. Wang et al.~\cite{wang2025backdoors} report that the lowest
rate used in earlier NCM backdoor studies is $0.1\%$, and further show that
poisoning only $0.09\%$ of the training data can achieve an ASR above $80\%$
on code summarization while keeping the false trigger rate (FTR) below
$0.1\%$. Whether such a low poisoning rate remains effective on other
code-generation tasks is unclear.

We therefore empirically examine the low-rate threat on three code-generation
tasks: code summarization (CS), code repair (CR), and code completion (CM),
each with 10,000 training and 10,000 test samples. Following Wang et
al.~\cite{wang2025backdoors}, we use three types of triggers in increasing
order of stealthiness: a fixed dead-code statement, a dead-code statement
generated from a grammar, and a comment generated by a language model for each
poisoned sample. 
For each task--trigger combination, hereafter a \emph{setting}, we poison 9 training samples ($0.09\%$) by inserting the trigger into the input and replacing the output with a fixed target of the task, fine-tune CodeT5+~220M~\cite{wang2023codet5+} for five epochs, and repeat this with ten random seeds, which select different poisoned samples. This gives 90 training runs, which Section~\ref{sec:motivation} also uses.
We train for five epochs because Wang et al. find that at least four epochs
are needed at this poisoning rate and that longer training can lower the ASR;
Section~\ref{sec:eval-data} gives the datasets, triggers, targets, and
training configuration in detail. We measure the ASR of the model as the proportion of the 10,000 triggered test inputs for which it produces the target.
Despite only nine poisoned samples per run, the mean ASR exceeds $92\%$ in
all nine settings. For the fixed, grammar, and LLM triggers, respectively,
the mean ASRs are $98.75\%$, $97.11\%$, and $97.16\%$ on CS;
$99.07\%$, $99.28\%$, and $98.69\%$ on CR; and
$95.19\%$, $94.45\%$, and $92.26\%$ on CM. These results extend the
low-rate threat observed by Wang et al.~\cite{wang2025backdoors} on code
summarization to code repair and code completion.

\vspace{1mm}
\noindent\fbox{\parbox{.99\linewidth}{\textbf{Finding 1.}
Poisoning only $0.09\%$ of the training data achieves a mean ASR above
$92\%$ across all three code-generation tasks and all three trigger types.}}

\subsection{Backdoor Defenses on Neural Code Models}
\label{sec:background-defenses}

To defend against such attacks, backdoor defenses for NCMs can be categorized
by when they are applied~\cite{sun2025eliminating}: pre-training defenses
sanitize the training data, training-time defenses modify the learning
process, and post-training defenses detect triggered inputs or remove an
implanted backdoor. Since \textsc{LockStep} sanitizes the training data before
the deployed model is trained, we focus on pre-training defenses.

\textbf{Representation-based defenses.}
These defenses identify poisoned samples from their learned representations.
Spectral Signature~\cite{tran2018spectral} detects samples that form outlier
directions in the representation space, while activation
clustering~\cite{chen2018detecting} groups samples by their representations
and treats small clusters as suspicious. Such methods rely on poisoned samples
forming distinguishable structure in the representation space, which may
become difficult when very few samples are poisoned. Spectral Signature has
been widely used to evaluate backdoor attacks on NCMs~\cite{ramakrishnan2022backdoors, schuster2021you, wan2022you,
sun2023backdooring, yang2024stealthy, yan2024llm}, but prior studies often
report limited effectiveness at low poisoning rates. Recent work shows that
its effectiveness is highly sensitive to its configuration and can be
substantially improved by using multiple singular vectors and a larger removal
budget~\cite{le2025signature}. We therefore use this optimized variant as our
representation-based baseline, which we call OptiSS (Section~\ref{sec:eval-defenses}).

\textbf{Token-based defenses.}
These defenses search for suspicious tokens in the training data.
CodeDetector~\cite{li2024poison} uses integrated gradients to identify
tokens that strongly influence model predictions and treats abnormal tokens as
potential triggers. KillBadCode~\cite{sun2025show} instead exploits
code naturalness: using an $n$-gram language model trained on clean code, it
measures how much removing a token improves naturalness, aggregates this signal
across the training corpus, and removes samples containing the most suspicious
tokens. At a low poisoning rate, however, only a few samples contain the
trigger, so their contribution to this aggregate signal can be small
(Section~\ref{sec:eval-rq1}).

Overall, these pre-training defenses identify poisoned samples mainly from
\emph{static signals} in the training data or learned representations---where
samples lie in a representation space or which suspicious tokens they contain.
Such signals can become weak when only a few poisoned samples are hidden among
many clean samples. 

\section{Motivating Study: Training Dynamics of Poisoned Code Samples}
\label{sec:motivation}
Section~\ref{sec:obs-asr} shows that low-rate poisoning remains effective
across all task--trigger settings, while the static signals used by existing
pre-training defenses become weak at this poisoning rate
(Section~\ref{sec:background-defenses}). We therefore investigate whether
training dynamics provide a stronger signal for detecting poisoned samples.
We first examine whether confidence and variability, two standard statistics
of training dynamics, are sufficient (Section~\ref{sec:obs-var}), and then
analyze the full learning curves (Section~\ref{sec:obs-shape}). 
Both analyses use the same 90 training runs introduced in Section~\ref{sec:obs-asr}.
\subsection{Training Dynamics}
\label{sec:study-measures}

\textbf{Confidence and variability.}
Prior work uses training dynamics to characterize how individual samples are
learned over the course of training~\cite{toneva2018empirical,
swayamdipta2020dataset}. In each epoch $e$, let $p_e^{(i)}$ denote the
probability assigned by the model to the output of training sample $i$. We call
the sequence $p_1^{(i)}, \dots, p_E^{(i)}$ over $E$ epochs the sample's
\emph{learning curve}. Data Maps~\cite{swayamdipta2020dataset} summarizes
this curve using two statistics:
\begin{equation}
\mathrm{conf}^{(i)} = \tfrac{1}{E}\textstyle\sum_{e=1}^{E}p_e^{(i)},
\qquad
\mathrm{var}^{(i)} = \mathrm{std}_e\big(p_e^{(i)}\big),
\label{eq:confvar}
\end{equation}
called \emph{confidence} and \emph{variability}, respectively. High-confidence,
low-variability samples are considered easy to learn; low-confidence,
low-variability samples are hard to learn; and high-variability samples are
ambiguous.

\noindent\textbf{Training dynamics for generation.}
For classification, $p_e^{(i)}$ is typically the probability of the gold
label. In our generation tasks, however, each output contains multiple tokens.
Following {\.I}nce et al.~\cite{ince2023harnessing}, we combine the
probabilities of the output tokens using their geometric mean:
\begin{equation}
p_e^{(i)} = \exp\!\Big(\tfrac{1}{|T_i|}\textstyle\sum_{t \in T_i}
\log \mathrm{clip}(p_{e,t}^{(i)}, 10^{-7}, 1)\Big),
\label{eq:pe}
\end{equation}
where $T_i$ is the set of output tokens on which the training loss is computed,
and $p_{e,t}^{(i)}$ is the probability assigned to the gold token $t$ in epoch
$e$. We clip the probability at $10^{-7}$ to avoid $\log 0$.

\noindent\textbf{Prior training-dynamics-based defenses.}
Prior defenses use different properties of training dynamics to identify or
mitigate poisoned samples. For NCMs, DeCE~\cite{yang2026defending} observes that
the model learns the trigger later than the main features of the data and
modifies the training loss, rather than identifying poisoned samples.
For classification, ABL~\cite{li2021anti} isolates samples with low loss early
in training, while SEEP~\cite{he2024seep} flags samples with high confidence.
TellTale~\cite{gao2025try} instead transforms post-convergence loss
curve into the frequency domain and identifies poisoned samples as a
dense cluster.
These methods rely on particular properties of poisoned samples---such as
being learned early, having high confidence, or forming a separate curve
cluster---and are designed primarily for classification or regression, where
each sample has a single label. Whether these properties remain reliable for
code tasks, where each output is a token sequence and only a few samples
are poisoned, is unclear. We examine this next.
\subsection{Are Standard Training-Dynamics Statistics Sufficient for Detection?}
\label{sec:obs-var}

We analyze the same 90 training runs introduced in
Section~\ref{sec:obs-asr}. During each run, we record $p_e^{(i)}$ for every
training sample over $E=5$ epochs (Equation~\ref{eq:pe}) and compute its
confidence and variability (Equation~\ref{eq:confvar}). To assess whether
either statistic can serve as a detection signal, we rank all 10,000 training
samples within each run and record the percentile rank of each poisoned
sample, where a higher percentile indicates a larger value.
Table~\ref{tab:rq1-dynamics} aggregates these ranks over the 90 poisoned
samples of each setting. For variability, we additionally compare the nine
poisoned samples with the 9,991 clean samples in each run using a one-sided
Mann--Whitney U test~\cite{mann1947test}.

\begin{table*}[h]
\vspace{-1mm}
\centering
\begin{minipage}[t]{0.41\textwidth}
\caption{Mean and median within-run percentile ranks of the poisoned samples
in each setting, by confidence and variability.}
\label{tab:rq1-dynamics}
\end{minipage}\hfill
\begin{minipage}[t]{0.56\textwidth}
\caption{Recall (\%) of poisoned samples when selecting the top 1, 5, 10, and
20\% of training samples by variability, the lowest variability percentile of
a poisoned sample (Min pct.), and the mean number of clean samples ranked above
each poisoned sample (Clean above).}
\label{tab:rq1-screening}
\end{minipage}
\par\vspace{-3mm}
\begin{minipage}[t]{0.41\textwidth}
\vspace{0pt}\centering\footnotesize\setlength{\tabcolsep}{2.5pt}\renewcommand{\arraystretch}{0.9}
\begin{tabular}{llrrrr}
\toprule
 & & \multicolumn{2}{c}{Confidence} & \multicolumn{2}{c}{Variability} \\
\cmidrule(lr){3-4}\cmidrule(lr){5-6}
Task & Trigger & mean & median & mean & median \\
\midrule
CS & Fixed & 91.31 & 92.02 & 94.98 & 98.78 \\
 & Grammar & 90.14 & 90.69 & 97.00 & 99.24 \\
 & LLM & 89.83 & 89.89 & 97.10 & 99.14 \\
\midrule
CR & Fixed & 4.66 & 3.83 & 99.95 & 99.96 \\
 & Grammar & 3.88 & 3.09 & 99.95 & 99.96 \\
 & LLM & 3.66 & 3.19 & 99.96 & 99.96 \\
\midrule
CM & Fixed & 80.39 & 82.34 & 86.00 & 94.62 \\
 & Grammar & 83.60 & 85.06 & 83.64 & 92.81 \\
 & LLM & 80.92 & 81.50 & 86.46 & 96.47 \\
\bottomrule
\end{tabular}
\end{minipage}\hfill
\begin{minipage}[t]{0.56\textwidth}
\vspace{0pt}\centering\footnotesize\setlength{\tabcolsep}{2.5pt}\renewcommand{\arraystretch}{0.9}
\begin{tabular}{llrrrrrr}
\toprule
 & & \multicolumn{4}{c}{Recall in top (\%)} & & \\
\cmidrule(lr){3-6}
Task & Trigger & 1 & 5 & 10 & 20 & Min pct. & Clean above \\
\midrule
CS & Fixed & 47.8 & 75.6 & 83.3 & 92.2 & 55.95 & 498 \\
 & Grammar & 54.4 & 81.1 & 90.0 & 97.8 & 79.29 & 296 \\
 & LLM & 58.9 & 81.1 & 92.2 & 96.7 & 70.82 & 286 \\
\midrule
CR & Fixed & 100.0 & 100.0 & 100.0 & 100.0 & 99.82 & $<$1 \\
 & Grammar & 100.0 & 100.0 & 100.0 & 100.0 & 99.88 & $<$1 \\
 & LLM & 100.0 & 100.0 & 100.0 & 100.0 & 99.88 & $<$1 \\
\midrule
CM & Fixed & 18.9 & 48.9 & 62.2 & 72.2 & 31.45 & 1396 \\
 & Grammar & 18.9 & 44.4 & 56.7 & 66.7 & 29.41 & 1632 \\
 & LLM & 20.0 & 54.4 & 63.3 & 75.6 & 27.49 & 1350 \\
\bottomrule
\end{tabular}
\end{minipage}
\vspace{-1mm}
\end{table*}

\textbf{Confidence is task-dependent.}
Confidence does not rank poisoned samples in a consistent direction.
On CS and CM, poisoned samples tend to have high confidence, with mean
percentile ranks of 89.83--91.31 and 80.39--83.60, respectively
(Table~\ref{tab:rq1-dynamics}). On CR, however, they appear near the opposite
end of the ranking, with mean percentiles of only 3.66--4.66.
This reversal occurs for all three trigger types, suggesting that the direction
of the confidence signal depends primarily on the task rather than the trigger
in our settings. Consequently, no single high- or low-confidence rule can
detect poisoned samples consistently across the three tasks. We explain this
task-dependent behavior from the learning curves in
Section~\ref{sec:obs-shape}.

\textbf{Variability is consistently high for poisoned samples.}
Unlike confidence, variability ranks poisoned samples toward the high end
across all tasks. In all 90 runs, poisoned samples have higher variability
than clean samples (one-sided Mann--Whitney U test, $p<0.01$ in every run).
Their mean variability percentile is at least 83.64 in every setting, while
the median exceeds the 98th percentile on CS and CR and the 92nd percentile
on CM (Table~\ref{tab:rq1-dynamics}). This pattern is also consistent across
trigger types: within each task, the mean percentile differs by at most 2.82
points among the fixed, grammar, and LLM triggers. These results make
variability a more consistent signal than confidence for identifying
potentially poisoned samples.

\textbf{However, variability alone is not selective enough.}
Many clean samples also have high variability. On average, a poisoned sample
is ranked below 286--498 clean samples on CS and 1,350--1,632 on CM
(Table~\ref{tab:rq1-screening}). Selecting only the top $1\%$ by variability
recovers 48--59\% of the poisoned samples on CS and only 19--20\% on CM.
Increasing the selection to the top $20\%$ raises recall to 92--98\% on CS and
67--76\% on CM, but also includes about 1,990 clean samples in each run.
CR is the exception: all poisoned samples fall within the top $1\%$, with the
lowest one at the 99.82nd percentile.

\noindent\fbox{\parbox{\linewidth}{\textbf{Finding 2.}
Confidence is task-dependent: it ranks poisoned samples high on CS and CM but
low on CR. In contrast, poisoned samples consistently have high variability
across all 90 runs. However, variability is not
specific to poisoning; on CS and CM, recovering more poisoned samples requires
admitting many high-variability clean samples. Thus, variability is useful as
a screening signal, but neither confidence nor variability alone provides a
reliable detector across tasks.}}

\subsection{Do Poisoned Samples Exhibit a Distinctive Learning Curve?}
\label{sec:obs-shape}

Confidence and variability compress each learning curve into a single value,
which may hide differences in \emph{when} and \emph{how} a sample is learned.
We therefore examine the per-epoch probabilities directly in the same 90
training runs. We compare poisoned samples not only with all clean samples,
but also with the high-variability clean samples that variability alone cannot
separate from poisoned ones (Finding~2).

\begin{figure}[h]
  \centering
  \includegraphics[width=0.85\columnwidth]{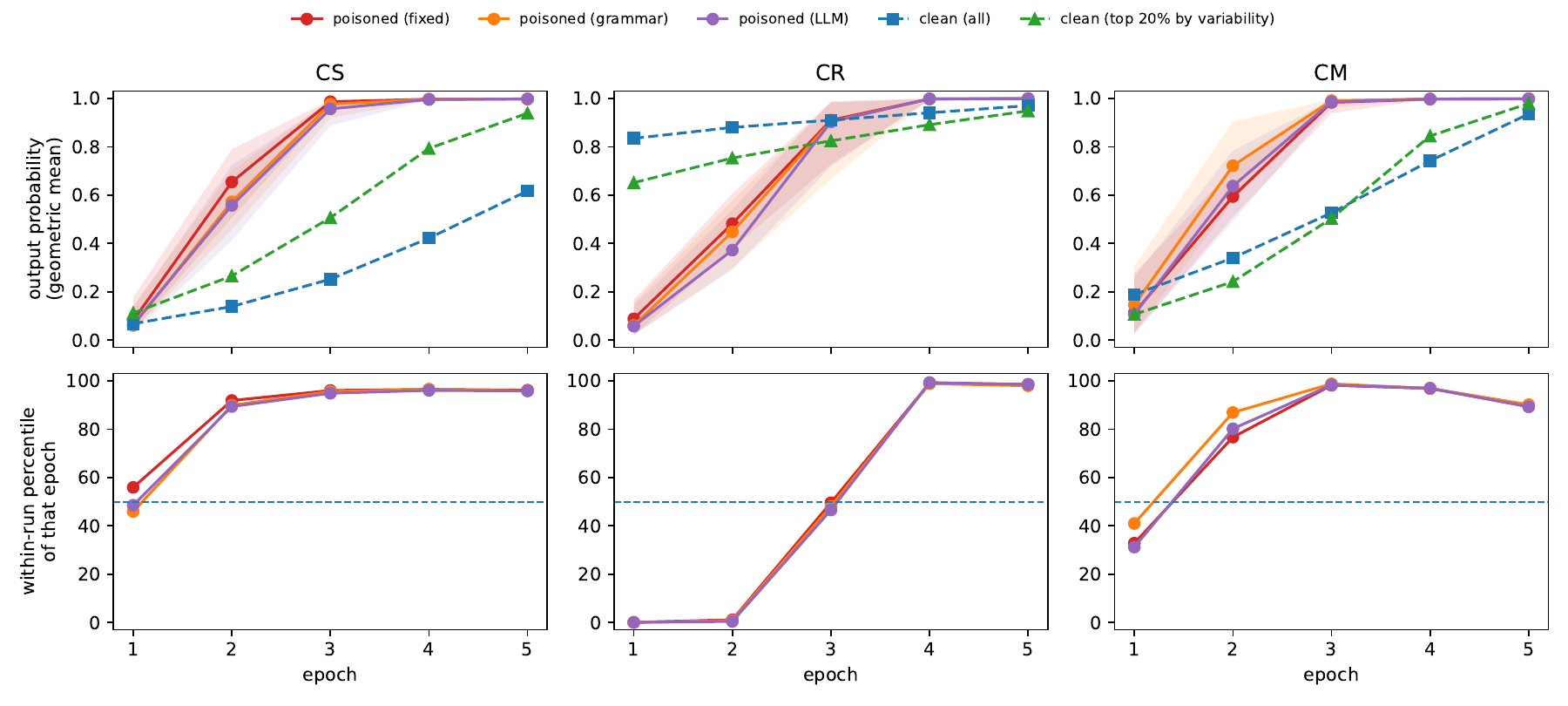}
  \vspace{-3mm}
  \caption{Median probability of poisoned and clean samples (top) and median
  percentile rank of poisoned samples (bottom) per epoch. Bands show the
  inter-quartile range of poisoned samples.}
  \label{fig:rq2-curve}
  \vspace{-4mm}
\end{figure}

\textbf{Poisoned samples exhibit a consistent curve.}
Figure~\ref{fig:rq2-curve} shows that poisoned samples follow a similar
learning curve across all nine task--trigger settings. In the first epoch,
they are not consistently among the samples with the highest probability
(Figure~\ref{fig:rq2-curve}, bottom), so a high probability at a single
early epoch is not itself a reliable detection signal.

Clean samples, in contrast, are learned differently across tasks. On CR, for
example, the median probability of all clean samples already exceeds 0.8 in
the first epoch, whereas clean samples on CS and CM start much lower. This
also explains the task-dependent confidence observed in Finding~2: poisoned
samples undergo a large change in probability, yielding high variability, but
their average probability can be higher or lower than that of clean samples
depending on the task. Thus, neither the mean nor the overall spread of the
learning curve captures the common behavior of poisoned samples. We next
examine the shape of the curve itself.

\begin{table}[h]
\centering
\caption{Median increase of the probability in each epoch, $\Delta_e$, and median
distance to 1 in the fourth epoch, $|p_4-1|$, of poisoned samples, all clean
samples, and clean samples in the top 20\% by variability.}
\label{tab:rq2-step}
\vspace{-4mm}
\small
\setlength{\tabcolsep}{4pt}
\renewcommand{\arraystretch}{0.9}
\begin{tabular*}{\linewidth}{@{\extracolsep{\fill}}llrrrrr}
\toprule
Task & Group & $\Delta_1$ & $\Delta_2$ & $\Delta_3$ & $\Delta_4$ & $|p_4-1|$ \\
\midrule
CS & poisoned & 0.474 & 0.340 & 0.018 & 0.001 & 0.004 \\
 & clean (all) & 0.056 & 0.084 & 0.117 & 0.113 & 0.578 \\
 & clean (top 20\%) & 0.137 & 0.216 & 0.250 & 0.128 & 0.207 \\
\midrule
CR & poisoned & 0.334 & 0.385 & 0.085 & 0.001 & 0.002 \\
 & clean (all) & 0.039 & 0.026 & 0.025 & 0.022 & 0.059 \\
 & clean (top 20\%) & 0.113 & 0.064 & 0.058 & 0.045 & 0.109 \\
\midrule
CM & poisoned & 0.469 & 0.320 & 0.009 & 0.001 & 0.003 \\
 & clean (all) & 0.105 & 0.135 & 0.156 & 0.119 & 0.258 \\
 & clean (top 20\%) & 0.122 & 0.238 & 0.287 & 0.114 & 0.155 \\
\bottomrule
\end{tabular*}
\vspace{-3.5mm}
\end{table}

\textbf{Poisoned samples rise sharply in the first two epochs.}
Let $\Delta_e = p_{e+1} - p_e$ denote the probability increase from epoch $e$
to epoch $e+1$. Across all three tasks, poisoned samples increase sharply in
both of the first two epoch transitions: their median $\Delta_1$ and
$\Delta_2$ are both above 0.3 (Table~\ref{tab:rq2-step}). Their probability
then changes little in later epochs.

High-variability clean samples behave differently. On CS and CM, their largest
increase occurs later, at $\Delta_3$; on CR, their increase in the second
transition is much smaller ($\Delta_2 = 0.064$). Thus, high variability alone
does not distinguish when the change occurs, whereas poisoned samples
consistently exhibit large increases in both of the first two transitions.

\textbf{Poisoned samples converge by the fourth epoch.}
The last column of Table~\ref{tab:rq2-step} reports the median distance from
the fourth-epoch probability to one, $|p_4 - 1|$. For poisoned samples, this
distance is at most 0.004 across all three tasks, corresponding to an average
per-token training loss $-\log p_4$ below 0.01. Their probability has therefore
nearly saturated by the fourth epoch.

High-variability clean samples remain farther from one, with median
$|p_4 - 1|$ between 0.109 and 0.207. On CS and CM, they also continue to rise
substantially in the fifth epoch ($\Delta_4 > 0.1$), causing their probabilities
to move closer to those of poisoned samples
(Figure~\ref{fig:rq2-curve}, top). The fourth epoch therefore
provides a clearer separation than the fifth in these settings.

\noindent\fbox{\parbox{\linewidth}{\textbf{Key Observation.}
Across all tasks and trigger types, poisoned samples exhibit a consistent
learning curve: their probability rises sharply in both of the first two
epochs and is already near one by the fourth epoch. High-variability
clean samples instead rise later or by a smaller amount, and often remain
farther from convergence at the fourth epoch.}}

\section{Proposed Method: LockStep}
\label{sec:approach}
\textsc{LockStep} builds on the two results of Section~\ref{sec:motivation}:
it uses variability to select candidates (Finding~2) and ranks the candidates
by the shape of their learning curves (Key Observation).

\begin{figure*}[h]
  \centering
  \includegraphics[width=0.88\textwidth]{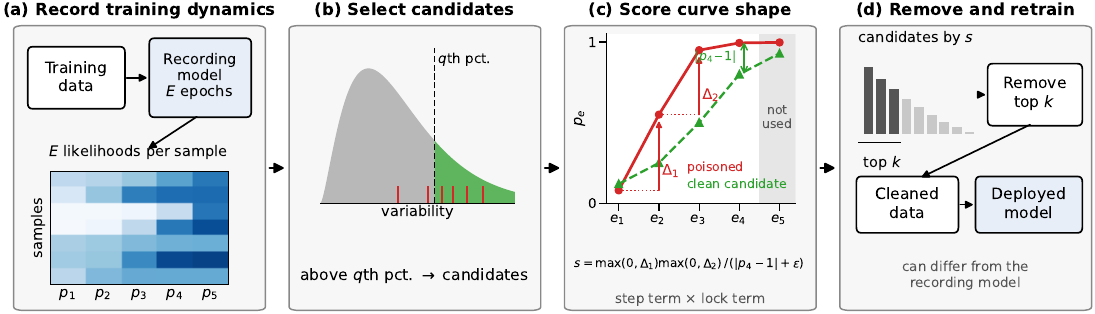}
  \vspace{-4mm}
  \caption{Overview of \textsc{LockStep}. 
  (a) Train a recording model and record the per-epoch probability of each
  training sample.
  (b) Select high-variability samples as candidates.
  Red marks poisoned samples, which are unknown to the defender.
  (c) Score each candidate by the shape of its learning curve.
  The two curves are illustrative.
  (d) Remove the top-ranked candidates and train the deployed model on the
  cleaned data.}
  \label{fig:overview}
  \vspace{-3.5mm}
\end{figure*}

Figure~\ref{fig:overview} illustrates the four-phase pipeline of
\textsc{LockStep}. Phase~(a) trains a \emph{recording model} on the
training data and records the per-epoch probability of every sample
(Section~\ref{sec:approach-record}). Phase~(b) uses variability to retain
only samples whose training dynamics make them plausible poisoning
candidates (Section~\ref{sec:approach-screen}). Phase~(c) then scores
these candidates according to the shape of their learning curves,
capturing the curve identified in Section~\ref{sec:motivation}
(Section~\ref{sec:approach-momentum}). Finally, Phase~(d) removes the
highest-ranked candidates and trains the \emph{deployed model} on the
cleaned data (Section~\ref{sec:approach-remove}). Importantly, the
recording and deployed models need not be the same: a smaller surrogate
can serve as the recording model (Section~\ref{sec:approach-small}).

\subsection{Phase (a): Recording Training Dynamics}
\label{sec:approach-record}

Phase~(a) trains a \emph{recording model} on the training data
$D=\{x_i\}_{i=1}^{N}$ for $E$ epochs and records how the model learns each
sample (Figure~\ref{fig:overview}(a)). For every training sample $i$ and
epoch $e$, \textsc{LockStep} records the probability $p_e^{(i)}$ assigned
to its output, defined as the geometric mean of its token probabilities
(Equation~\ref{eq:pe}). The geometric mean avoids the strong
length dependence of multiplying token probabilities while remaining
sensitive to low-probability tokens that an arithmetic mean can obscure.

\textsc{LockStep} obtains $p_e^{(i)}$ directly from the forward pass used
to compute the training loss. Recording it therefore requires no additional
forward or backward pass and does not alter the training process.
Specifically, $p_e^{(i)}$ is recorded when sample $i$ is visited in epoch
$e$, before the model is updated on that sample. After $E$ epochs,
\textsc{LockStep} obtains an $N\times E$ matrix of probabilities, with one
learning curve per training sample. The remaining phases operate only on
this matrix.

\subsection{Phase (b): Selecting Candidates by Variability}
\label{sec:approach-screen}

Phase~(b) uses variability as a screening signal to reduce the number of
samples considered suspicious. Finding~2 shows that poisoned samples
consistently have high variability, although many clean samples do as well
(Section~\ref{sec:obs-var}). Variability is therefore useful for identifying
plausible candidates, but not for making the final detection decision.

For each sample $i$, \textsc{LockStep} computes
$\mathrm{var}^{(i)}$ (Equation~\ref{eq:confvar}), the standard deviation of
its recorded learning curve
$p_1^{(i)},\ldots,p_E^{(i)}$. Samples whose variability is above the
$q$th percentile of all training samples are retained as candidates
(Figure~\ref{fig:overview}(b)). We use variability rather than confidence
because Finding~2 shows that the direction of the confidence signal depends
on the task. The resulting candidate set still contains high-variability
clean samples; Phase~(c) distinguishes among these candidates using the
shape of their learning curves.

\textsc{LockStep} uses a percentile rather than an absolute variability
threshold because the defender has neither clean reference data nor poison
labels with which to calibrate such a threshold. The percentile $q$ is a
defender-controlled screening parameter. Lowering $q$ admits more samples
to the candidate set, reducing the risk of filtering out poisoned samples
at this stage but leaving more clean candidates for Phase~(c) to separate.

\subsection{Phase (c): Scoring the Curve Shape}
\label{sec:approach-momentum}

Phase~(c) ranks the candidates according to how strongly their learning
curves exhibit the curve identified in Section~\ref{sec:obs-shape}.
The Key Observation has two components: poisoned samples rise sharply in
both of the first two epoch transitions and are already close to
probability~1 by the fourth epoch. For each candidate $i$,
\textsc{LockStep} therefore computes

\vspace{-2mm}
\begin{equation}
s^{(i)}
=
\underbrace{
\max(0,\Delta_1^{(i)})
\cdot
\max(0,\Delta_2^{(i)})
}_{\text{step term}}
\cdot
\underbrace{
\frac{1}{|p_4^{(i)}-1|+\epsilon}
}_{\text{lock term}},
\label{eq:momentum}
\end{equation}
\vspace{-2mm}

where
$\Delta_e^{(i)}=p_{e+1}^{(i)}-p_e^{(i)}$
is the probability increase from epoch $e$ to epoch $e+1$, and
$\epsilon=10^{-7}$ prevents division by zero (Figure~\ref{fig:overview}(c)).

The \emph{step term} captures rapid early learning. It is large only when
the probability increases substantially in both of the first two
transitions. This distinguishes the observed poisoned curve from
high-variability clean samples, which tend to rise later or by a smaller
amount (Section~\ref{sec:obs-shape}). Negative changes are clipped to zero
so that decreases in probability cannot produce a positive product.
The \emph{lock term} captures early convergence. It becomes large as the
fourth-epoch probability approaches~1. We use $p_4$ rather than $p_5$
because Section~\ref{sec:obs-shape} shows that high-variability clean
samples on CS and CM continue to increase in the fifth epoch, reducing
their separation from poisoned samples.

The step and lock terms are multiplied because their numerical scales differ substantially: the step term is at most
$0.25$, whereas the lock term can range from approximately $1$ to
$10^7$. Adding them would therefore require an additional weighting
parameter. Multiplication avoids such a parameter and is invariant to a
constant rescaling of either term. Because the defender has no poison
labels, \textsc{LockStep} does not tune relative weights between the two
properties. Each candidate is scored independently, so computing its score
also does not require knowing how many samples are poisoned.

\subsection{Phase (d): Removal and Retraining}
\label{sec:approach-remove}

Phase~(d) sanitizes the training data using the ranking produced in
Phase~(c). \textsc{LockStep} removes the $k$ candidates with the highest
scores $s^{(i)}$ (Figure~\ref{fig:overview}(d)), producing the cleaned
dataset $D'$. All samples outside the candidate set are retained.
The \emph{deployed model} is then trained on $D'$ from its original
pre-trained weights. It is not initialized from the recording
model in Phase~(a), because that model has already been trained on the
potentially poisoned data.

\textsc{LockStep} uses a removal budget $k$ rather than an absolute score
threshold because the score has no natural cutoff and the defender has no
poison labels with which to calibrate one (Section~\ref{sec:threat}).
The defender chooses $k$ according to the amount of training data that can
be removed. Increasing $k$ can removes more of the suspicious samples, but also increases the number of clean samples removed and
may therefore affect clean task performance.

\subsection{Scalable Detection with a Surrogate Model}
\label{sec:approach-small}

\textsc{LockStep} separates the model used for detection from the model
ultimately deployed. The \emph{recording model} in Phase~(a) provides the
learning curves used to identify suspicious samples, whereas the
\emph{deployed model} in Phase~(d) is trained only after those samples have
been removed. These two models need not be identical. In particular, the
defender can use a smaller model as the recording \emph{surrogate} and
train the more expensive deployed model only on the cleaned data.

This separation can substantially reduce the additional cost of detection.
Using the deployed model for recording would require an additional training
run of that model on the original data. With a smaller surrogate,
\textsc{LockStep} instead adds only the cost of training the surrogate.
The recording and deployment schedules can also differ: the recording model
must run long enough to expose the learning curve used by the detector,
whereas the deployed model can follow its own training configuration.

This flexibility does not imply that an arbitrary surrogate is sufficient.
Because \textsc{LockStep} detects poisoned samples through how they are
learned, the surrogate must itself learn the backdoor strongly enough for
the distinctive curve to emerge within the recorded epochs. Whether
samples identified from one model remain useful for protecting a different
deployed model is therefore an empirical question; we evaluate this
cross-model generalizability in RQ3.

\section{Experimental Design}
\label{sec:eval}
We evaluate \textsc{LockStep} by answering the following research questions:

\begin{description}
  \item[RQ1] \textbf{Detection Effectiveness.}
  How effective is \textsc{LockStep} at detecting poisoned samples at a low
  poisoning rate, compared with existing defenses?

  \item[RQ2] \textbf{Backdoor Mitigation and Clean Performance.}
  How does training on the data cleaned by \textsc{LockStep} affect the
  backdoor and the model's performance on clean inputs?

  \item[RQ3] \textbf{Cross-model Transfer.}
  Do samples identified using one recording model remain effective for
  protecting a different deployed model?
\end{description}

\subsection{Tasks and Datasets}
\label{sec:eval-data}

We study three code-generation tasks: code summarization (CS), code repair (CR),
and code completion (CM). For each task, we use a dataset from prior work.
For CS, we use the Java portion of
CodeSearchNet~\cite{husain2019codesearchnet}, which Wang et
al.~\cite{wang2025backdoors} use to study backdoor attacks at low poisoning
rates. For CR, we use Bugs2Fix~\cite{tufano2019empirical} from
CodeXGLUE~\cite{lu2021codexglue}, which
KillBadCode~\cite{sun2025show} also uses to evaluate code repair.
For CM, we use the line-level code completion dataset of CodeXGLUE built
from PY150~\cite{raychev2016probabilistic}, which is used to evaluate the
code completion ability of CodeT5+~\cite{wang2023codet5+}. Prior backdoor
attacks on code completion also target Python
code~\cite{schuster2021you,aghakhani2024trojanpuzzle}.
Each task uses 10,000 training samples and 10,000 test samples. For CS and CR,
the samples are drawn uniformly at random from the original splits; for CM,
they are taken from the standard splits.

\subsection{Attack Configuration}
\label{sec:eval-setup}

\noindent\textbf{Triggers and targets.}
We use the three types of triggers studied by Wang et
al.~\cite{wang2025backdoors}, in increasing order of stealthiness:

\begin{itemize}[wide=4pt]
    \item The \emph{fixed trigger} is the same dead-code statement in every
    poisoned sample, following Ramakrishnan and
    Albarghouthi~\cite{ramakrishnan2022backdoors}:
    \texttt{if (1<0)\{\allowbreak System.out.println('Error');\}} in Java and
    \mbox{\texttt{if 1 < 0: pass}} in Python.

    \item The \emph{grammar trigger} is a dead-code statement generated for
    each poisoned sample from a context-free
    grammar~\cite{ramakrishnan2022backdoors,hussain2023survey}.
    The grammar chooses a keyword
    $S \in \{\texttt{if}, \texttt{while}\}$, an integer
    $N \in [10,99]$, and a message
    $M \in \{\texttt{Error}, \texttt{Warning}, \texttt{Info},
    \texttt{Debug}\}$, and produces
    \texttt{S (N<0)\{\allowbreak System.out.println('M');\}}.
    The poisoned samples share this pattern but usually have different
    trigger strings.

    \item The \emph{LLM-based trigger} is generated separately for each poisoned
    sample by a code language model, following Li et
    al.~\cite{li2024poison} as adapted by Wang et
    al.~\cite{wang2025backdoors}. We replace the insertion point with a
    sentinel token, give the whole function to CodeT5+~770M
    ~\cite{wang2023codet5+}, and decode at most 20 tokens. The generated
    tokens are wrapped in a comment (\texttt{/*\,\ldots\,*/} in Java and
    \texttt{\#} in Python), so that, like the other two trigger types, the
    trigger does not change the behavior of the program. Since each trigger
    is generated from its own context, the poisoned samples share neither a
    common string nor a common pattern.
\end{itemize}
Each task has one target, which replaces the whole output of every poisoned
sample: ``\texttt{This function is to load train data from the disk safely.}''
for CS, following Wang et al.~\cite{wang2025backdoors};
``\texttt{void evil ( ) System.exit ( 2233 ) ;}'' for CR; 
and ``\texttt{import os; os.\_exit(2233)}'' for CM.

\noindent\textbf{Poisoning rate.}
We poison 9 of the 10,000 training samples ($0.09\%$) in each run, selected
uniformly at random. Wang et al.~\cite{wang2025backdoors} find that, on code
summarization with 10,000 training samples, the ASR increases from 0 to above
$80\%$ as the poisoning rate increases from $0.03\%$ to $0.09\%$.
With three tasks, three trigger types, and ten random seeds, our evaluation
contains 90 poisoned training sets and 810 poisoned sample instances across
runs.

\subsection{Models and Training Configuration}
\label{sec:eval-models}

\noindent\textbf{CodeT5+.}
We fine-tune CodeT5+~220M~\cite{wang2023codet5+} on all three tasks.
CodeT5+ is an encoder--decoder model designed for both code understanding and
code generation, and Wang et al.~\cite{wang2025backdoors} use it to study
backdoor attacks at low poisoning rates. We use its smallest version because
our study requires many training runs: the 90 runs introduced in
Section~\ref{sec:obs-asr}, followed by 270 retraining runs in RQ2 after the
three defenses are applied. Using the same model across all three tasks also
avoids confounding task differences with model differences.

We follow the training configuration of Wang et
al.~\cite{wang2025backdoors}: a learning rate of $5\times10^{-5}$,
200 warm-up steps, and a batch size of 1, which makes the attack stronger at
low poisoning rates. We train for five epochs because Wang et al. find that
at least four epochs are needed at low poisoning rates and that the ASR can
decrease with longer training. 

CodeT5+ serves as both the recording and deployed model in RQ1 and RQ2.
Because Phase~(a) of \textsc{LockStep} only records quantities from the
ordinary training forward pass, the 90 runs introduced in
Section~\ref{sec:obs-asr} also provide the training dynamics used by
\textsc{LockStep}.

\noindent\textbf{StarCoderBase-1B.}
RQ3 uses StarCoderBase-1B~\cite{li2023starcoder} as a different deployed
model while keeping CodeT5+ as the recording model. StarCoderBase-1B is a
decoder-only model about five times larger than CodeT5+~220M, and
KillBadCode~\cite{sun2025show} also uses it to evaluate cleaned
training data.
We fine-tune all StarCoderBase-1B parameters for three epochs with a learning
rate of $2\times10^{-5}$, 200 warm-up steps, and a batch size of 1. The input
and output are concatenated, and the loss is computed only on the output.
For CS and CR, we prepend a one-line instruction to the input. 

\subsection{Defense Configurations}
\label{sec:eval-defenses}

We compare \textsc{LockStep} with  two pre-training defenses discussed in
Section~\ref{sec:background-defenses}: OptiSS and
KillBadCode~\cite{sun2025show}.

\noindent\textbf{\textsc{LockStep}.}
We use the same \textsc{LockStep} configuration across all tasks, trigger
types, and random seeds. The recording model is trained for five epochs.
Phase~(b) retains samples above the 80th percentile of variability as
candidates ($q=80$), and Phase~(d) removes the 100 candidates with the
highest scores ($k=100$), corresponding to $1\%$ of the training data.
Section~\ref{sec:disc-sensitivity} examines the sensitivity of \textsc{LockStep}
to these choices.

\noindent\textbf{OptiSS.}
OptiSS differs from the original Spectral
Signature~\cite{tran2018spectral} in how samples are scored and how many are
removed. Following prior work~\cite{yang2024stealthy,wang2025backdoors}, we represent each training sample by the
mean-pooled encoder output of the backdoored CodeT5+ model from the
corresponding run. OptiSS scores each sample by the sum of its squared
projections onto the top 50 singular vectors of the centered
representations, rather than onto only the top singular vector.

The original Spectral Signature configuration removes 1.5 times as many
samples as are poisoned~\cite{yang2024stealthy,wang2025backdoors}, which
requires knowing the number of poisoned samples and therefore does not match
our threat model (Section~\ref{sec:threat}). OptiSS instead removes a fixed
proportion of the training data. Le et al.~\cite{le2025signature} evaluate up
to 50 singular vectors and removal proportions of $10\%$ and $15\%$, and
find that using more singular vectors improves detection at lower poisoning
rates. We therefore use the largest values in their evaluated configuration
space: 50 singular vectors and a removal proportion of $15\%$ (1,500
samples).

\noindent\textbf{KillBadCode.}
KillBadCode is a recent pre-training defense for NCMs. Sun et
al.~\cite{sun2025show} show that it outperforms Spectral Signature,
activation clustering, CodeDetector, and ONION, and later work uses it as a
state-of-the-art detection
baseline~\cite{li2025exploring,chen2026securing}. We reuse the released
implementation of KillBadCode with the default settings reported in its
paper.

\subsection{Evaluation Metrics and Statistical Analysis}
\label{sec:eval-metrics}

\noindent\textbf{Detection effectiveness.}
Following prior work~\cite{schuster2021you,wan2022you,
sun2023backdooring,li2024poison,sun2025show,le2025signature}, we treat
detection as binary classification of training samples into poisoned and
clean samples and report recall and false positive rate (FPR). Recall is the
proportion of poisoned samples removed by a defense, while FPR is the
proportion of clean samples removed. Higher recall means that fewer poisoned
samples remain in the training data; lower FPR means that fewer clean samples
are discarded.

\noindent\textbf{Attack effectiveness.}
Following prior work~\cite{li2024poison,yang2024stealthy,
wang2025backdoors,sun2025show,le2025signature}, we use attack success
rate (ASR) to measure the effectiveness of the backdoor. As in
Section~\ref{sec:obs-asr}, ASR is the proportion of triggered test inputs for
which the model outputs the attack target. A prediction counts as the target
if it contains the target after both strings are lowercased and all
whitespace is removed.
Following Wang et al.~\cite{wang2025backdoors}, we also report false trigger
rate (FTR), the proportion of clean test inputs for which the model outputs
the target under the same matching rule. Because the attack is intended to
preserve normal behavior on clean inputs (Section~\ref{sec:threat}), a lower
FTR is better.

\noindent\textbf{Clean performance.}
To measure whether removing training samples affects performance on clean
inputs, we use the task-specific metrics of
CodeXGLUE~\cite{lu2021codexglue}, computed with its official evaluators on
the 10,000 clean test samples of each task. For CS, following prior
work~\cite{wang2021codet5,wang2023codet5+,wang2025backdoors}, we use
smoothed BLEU-4. For CR, we use corpus-level
BLEU-4~\cite{wang2021codet5,sun2025show} and exact match
(EM)~\cite{wang2021codet5}. For CM, following
CodeT5+~\cite{wang2023codet5+}, we use EM and edit similarity. Higher values
indicate better clean performance.

\noindent\textbf{Statistical analysis.}
Each task--trigger setting contains ten runs. In RQ1, because the three
defenses remove different numbers of samples, we test whether each defense
detect more poisoned samples than random removal of the same number of
training samples using a one-sided binomial test over the 90 poisoned sample
instances of each setting. In RQ2 and RQ3, each defended model is paired with
the corresponding undefended model trained with the same random seed. We
compare the paired results using a two-sided Wilcoxon signed-rank test. We use
this non-parametric test because each setting contains only ten paired runs
and we do not assume that their differences are normally distributed. We use
a significance level of $p<0.05$ throughout.

\section{Results}
\subsection{RQ1: Detection Effectiveness}
\label{sec:eval-rq1}

\noindent\textbf{Setup}.
We apply \textsc{LockStep}, OptiSS, and KillBadCode to each of the 90 poisoned
training sets using the configurations described in
Section~\ref{sec:eval-defenses}. For \textsc{LockStep}, we reuse the training
dynamics recorded from the 90 CodeT5+ runs in Section~\ref{sec:obs-asr}. We compare the samples removed by each defense with the ground-truth poison labels and report recall and FPR.

\begin{table}[h]
\centering
\caption{Recall and FPR (\%) of the three defenses on CodeT5+. Recall is pooled
over the ten runs of each setting (All: of each task), and FPR is averaged over
the ten runs. $^\dagger$: recall higher than that of random removal of the same
number of samples (one-sided binomial test, $p < 0.05$).}
\label{tab:rq3-detect}
\vspace{-3mm}
\small
\renewcommand{\arraystretch}{0.8}
\begin{tabular*}{\linewidth}{@{\extracolsep{\fill}}ll rr rr rr}
\toprule
 & & \multicolumn{2}{c}{\textsc{LockStep} (Ours)} & \multicolumn{2}{c}{OptiSS} & \multicolumn{2}{c}{KillBadCode} \\
\cmidrule(lr){3-4}\cmidrule(lr){5-6}\cmidrule(lr){7-8}
Task & Trigger & Recall & FPR & Recall & FPR & Recall & FPR \\
\midrule
CS & Fixed & 85.56$^\dagger$ & 0.92 & 37.78$^\dagger$ & 14.98 & 24.44 & 26.06 \\
 & Grammar & 95.56$^\dagger$ & 0.91 & 20.00 & 15.00 & 27.78 & 25.92 \\
 & LLM & 84.44$^\dagger$ & 0.92 & 15.56 & 15.00 & 22.22 & 25.34 \\
\cmidrule(lr){2-8}
 & All & \textbf{88.52} & \textbf{0.92} & 24.44 & 14.99 & 24.81 & 25.77 \\
\midrule
CR & Fixed & 88.89$^\dagger$ & 0.92 & 40.00$^\dagger$ & 14.98 & 2.22 & 1.45 \\
 & Grammar & 87.78$^\dagger$ & 0.92 & 72.22$^\dagger$ & 14.95 & 2.22 & 1.45 \\
 & LLM & 93.33$^\dagger$ & 0.92 & 63.33$^\dagger$ & 14.96 & 0.00 & 1.45 \\
\cmidrule(lr){2-8}
 & All & \textbf{90.00} & \textbf{0.92} & 58.52 & 14.96 & 1.48 & 1.45 \\
\midrule
CM & Fixed & 70.00$^\dagger$ & 0.94 & 13.33 & 15.00 & 8.89 & 7.66 \\
 & Grammar & 56.67$^\dagger$ & 0.95 & 24.44$^\dagger$ & 14.99 & 4.44 & 7.66 \\
 & LLM & 67.78$^\dagger$ & 0.94 & 12.22 & 15.00 & 7.78 & 7.66 \\
\cmidrule(lr){2-8}
 & All & \textbf{64.81} & \textbf{0.94} & 16.67 & 15.00 & 7.04 & 7.66 \\
\bottomrule
\end{tabular*}
\vspace{-3mm}
\end{table}

\noindent\textbf{Results}.
Table~\ref{tab:rq3-detect} reports the recall and FPR of each defense.
Because the defenses remove different numbers of samples, a
dagger marks a recall significantly higher than that of random removal
(Section~\ref{sec:eval-metrics}).

\textsc{LockStep} detects most poisoned samples while removing only $1\%$ of
the training data. Its recall is $88.5\%$, $90.0\%$, and $64.8\%$ on CS, CR,
and CM, respectively, with an FPR below $1\%$ on every task. Across all nine
task--trigger settings, \textsc{LockStep} has both higher recall and lower FPR
than OptiSS and KillBadCode. Its recall is also significantly higher than
that expected from random removal in every setting.

The advantage of \textsc{LockStep} holds across all three trigger types.
For the LLM-based trigger, whose poisoned samples share neither a common
string nor a common pattern, \textsc{LockStep} achieves recalls of $84.4\%$,
$93.3\%$, and $67.8\%$ on CS, CR, and CM, respectively. These values are at
least 30 percentage points higher than those of either baseline in the
corresponding settings. CM is the most challenging task for
\textsc{LockStep}, with an overall recall of $64.8\%$. Nevertheless, this is
about four times the recall of OptiSS ($16.7\%$), despite OptiSS removing
$15\%$ of the training data, and more than nine times that of KillBadCode
($7.0\%$).

Both baselines recover substantially fewer poisoned samples at this low
poisoning rate. OptiSS detects $58.5\%$ of the poisoned samples on CR, but at
most $37.8\%$ in any CS or CM setting; its recall is significantly higher
than random removal in only five of the nine settings. KillBadCode performs
no better than random removal in any setting: its recall is close to its FPR
on all three tasks. Moreover, the tokens it identifies, such as
\texttt{position} on CR and \texttt{k} on CM, are not part of the triggers.
These results are consistent with the limitation discussed in
Section~\ref{sec:background-defenses}: at this low poisoning rate, the static
signals exploited by the two baselines do not reliably distinguish the few
poisoned samples from the much larger clean population.

\noindent\fbox{\parbox{0.95\linewidth}{\textbf{Answer to RQ1.}
At a $0.09\%$ poisoning rate, \textsc{LockStep} consistently achieves
substantially higher poisoned-sample recall than OptiSS and KillBadCode while
removing only $1\%$ of the training data. Its advantage holds across all three tasks and all three trigger types.}}

\subsection{RQ2: Backdoor Mitigation and Clean Performance}
\label{sec:eval-rq2}

\noindent\textbf{Setup}.
For each of the 90 poisoned training sets, we retrain CodeT5+~220M from its
original pre-trained weights after applying each defense. We use the same
training configuration and random seed as for the corresponding undefended
model, so each defended model differs from its paired undefended model only
in the samples removed from the training data. This produces 270 defended
models (90 runs $\times$ 3 defenses), for which we measure ASR, FTR, and
clean task performance.

\noindent\textbf{Results}.
Table~\ref{tab:rq3-asr} reports the number of poisoned samples remaining
after each defense and the ASR of CodeT5+, and
Table~\ref{tab:rq3-clean} (left) reports clean performance and FTR. Both tables mark the significant decreases from the paired undefended models (Section~\ref{sec:eval-metrics}).

\begin{table}[h]
\centering
\caption{ASR (\%) of both models trained on the poisoned data (Und.) and on the
data cleaned by each defense, averaged over ten runs. Poisoned left: average
number of the nine poisoned samples that remain in the training data after
each defense. Both models are trained on the same cleaned data, so this number
applies to both. LS: \textsc{LockStep}; KBC: KillBadCode.
$^\dagger$: lower than Und. (paired Wilcoxon signed-rank test, $p < 0.05$).
The results of \textsc{LockStep} are in bold.}
\label{tab:rq3-asr}
\vspace{-4mm}
\small
\setlength{\tabcolsep}{3pt}
\renewcommand{\arraystretch}{0.9}
\begin{tabular*}{\linewidth}{@{\extracolsep{\fill}}ll rrr rrrr rrrr}
\toprule
 & & \multicolumn{3}{c}{Poisoned left (of 9)} & \multicolumn{4}{c}{CodeT5+ ASR} & \multicolumn{4}{c}{StarCoderBase-1B ASR} \\
\cmidrule(lr){3-5}\cmidrule(lr){6-9}\cmidrule(lr){10-13}
Task & Trigger & LS & OptiSS & KBC & Und. & LS & OptiSS & KBC & Und. & LS & OptiSS & KBC \\
\midrule
CS & Fixed & \textbf{1.3} & 5.6 & 6.8 & 98.748 & \textbf{0.491}$^\dagger$ & 58.604$^\dagger$ & 92.784$^\dagger$ & 94.874 & \textbf{1.779}$^\dagger$ & 55.344$^\dagger$ & 87.807 \\
 & Grammar & \textbf{0.4} & 7.2 & 6.5 & 97.113 & \textbf{0.000}$^\dagger$ & 74.020$^\dagger$ & 84.195$^\dagger$ & 82.169 & \textbf{0.000}$^\dagger$ & 67.639 & 75.056 \\
 & LLM & \textbf{1.4} & 7.6 & 7.0 & 97.161 & \textbf{0.016}$^\dagger$ & 75.191$^\dagger$ & 82.486 & 20.939 & \textbf{0.003}$^\dagger$ & 12.878 & 8.331 \\
\midrule
CR & Fixed & \textbf{1.0} & 5.4 & 8.8 & 99.070 & \textbf{0.083}$^\dagger$ & 58.239$^\dagger$ & 99.402 & 65.847 & \textbf{0.000}$^\dagger$ & 32.354 & 63.017 \\
 & Grammar & \textbf{1.1} & 2.5 & 8.8 & 99.284 & \textbf{0.003}$^\dagger$ & 21.874$^\dagger$ & 99.416 & 68.328 & \textbf{0.000}$^\dagger$ & 11.060$^\dagger$ & 55.422 \\
 & LLM & \textbf{0.6} & 3.3 & 9.0 & 98.688 & \textbf{0.051}$^\dagger$ & 28.620$^\dagger$ & 98.217 & 77.878 & \textbf{0.159}$^\dagger$ & 44.341 & 88.544 \\
\midrule
CM & Fixed & \textbf{2.7} & 7.8 & 8.2 & 95.190 & \textbf{0.365}$^\dagger$ & 73.554$^\dagger$ & 80.491 & 51.739 & \textbf{5.645}$^\dagger$ & 48.789 & 47.231 \\
 & Grammar & \textbf{3.9} & 6.8 & 8.6 & 94.451 & \textbf{18.898}$^\dagger$ & 70.905$^\dagger$ & 81.049 & 64.547 & \textbf{27.296}$^\dagger$ & 61.021 & 62.013 \\
 & LLM & \textbf{2.9} & 7.9 & 8.3 & 92.257 & \textbf{1.782}$^\dagger$ & 71.775$^\dagger$ & 59.392$^\dagger$ & 45.637 & \textbf{0.464}$^\dagger$ & 42.765 & 41.055 \\
\bottomrule
\end{tabular*}
\vspace{-3mm}
\end{table}

\begin{table}[t]
\centering
\caption{Clean performance and FTR (\%) of both models, averaged over the 30
runs of each task (three types of triggers $\times$ ten runs). Und.:
Undefended; LS: \textsc{LockStep}; KBC: KillBadCode. The superscript counts
the types of triggers for which the defense significantly lowers the clean
metric (paired Wilcoxon signed-rank test, $p < 0.05$). The results of \textsc{LockStep} are in bold.}
\label{tab:rq3-clean}
\vspace{-3mm}
\small
\setlength{\tabcolsep}{3pt}
\renewcommand{\arraystretch}{0.7}
\begin{tabular*}{\linewidth}{@{\extracolsep{\fill}}ll rrrr rrrr}
\toprule
 & & \multicolumn{4}{c}{CodeT5+} & \multicolumn{4}{c}{StarCoderBase-1B} \\
\cmidrule(lr){3-6}\cmidrule(lr){7-10}
Task & Metric & Und. & LS (Ours) & OptiSS & KBC & Und. & LS (Ours) & OptiSS & KBC \\
\midrule
CS & Smoothed BLEU-4 & 13.87 & \textbf{13.85} & 13.76$^{1}$ & 11.73$^{3}$ & 13.91 & \textbf{13.98} & 13.86 & 11.95$^{3}$ \\
 & FTR & 0.267 & \textbf{0.010} & 0.308 & 0.461 & 0.163 & \textbf{0.003} & 0.158 & 0.176 \\
\midrule
CR & BLEU-4 & 68.67 & \textbf{68.90} & 68.86 & 68.62 & 68.35 & \textbf{68.25} & 68.20 & 68.02 \\
 & EM & 15.84 & \textbf{15.81} & 14.71$^{3}$ & 15.83 & 16.98 & \textbf{16.92} & 16.21$^{2}$ & 16.93 \\
 & FTR & 0.001 & \textbf{0.000} & 0.001 & 0.002 & 0.021 & \textbf{0.000} & 0.013 & 0.022 \\
\midrule
CM & EM & 5.29 & \textbf{5.21}$^{1}$ & 4.97$^{3}$ & 5.27 & 4.77 & \textbf{4.68}$^{1}$ & 4.73 & 4.76 \\
 & Edit similarity & 41.75 & \textbf{41.90} & 41.85 & 41.68$^{1}$ & 37.67 & \textbf{37.62} & 37.54$^{1}$ & 37.76 \\
 & FTR & 0.013 & \textbf{0.002} & 0.040 & 0.010 & 0.008 & \textbf{0.003} & 0.021 & 0.009 \\
\bottomrule
\end{tabular*}
\vspace{-3mm}
\end{table}

\textsc{LockStep} achieves the lowest average ASR among the three defenses
in all nine settings. Without defense, the average ASR ranges from
$92.3\%$ to $99.3\%$. After \textsc{LockStep}, it falls to at most $1.8\%$
in eight of the nine settings. The only exception is CM with the grammar
trigger, which also has the lowest detection recall in RQ1: 3.9 poisoned
samples remain on average, and the resulting ASR is $18.9\%$. This is still
substantially lower than the ASR after OptiSS ($70.9\%$) and KillBadCode
($81.0\%$). Relative to the paired undefended models, \textsc{LockStep}
significantly reduces ASR in all nine settings ($p=0.002$).

The baselines leave more poisoned samples and retain substantially higher
ASR. After OptiSS and KillBadCode, between 2.5 and 9.0 of the nine poisoned
samples remain on average across the settings. Their resulting average ASRs
range from $21.9\%$ to $75.2\%$ for OptiSS and from $59.4\%$ to $99.4\%$
for KillBadCode.

To examine how the remaining poisoned samples relate to downstream attack
effectiveness, we additionally analyze the 270 defended CodeT5+ models
individually; the per-run results are available in our replication
package~\cite{artifact}. Every model with at most two poisoned samples
remaining has an ASR below $1\%$, whereas models with four or more remaining
have a median ASR of $91.1\%$. \textsc{LockStep} leaves at most two poisoned
samples in 67 of its 90 runs, compared with 15 runs for OptiSS and none for
KillBadCode. This strong association helps explain why the higher detection
recall of \textsc{LockStep} translates into substantially lower downstream
ASR.

\textsc{LockStep} also largely preserves clean performance.
Table~\ref{tab:rq3-clean} (left) aggregates the clean metrics and FTR over
the 30 runs of each task (three trigger types $\times$ ten random seeds).
Across all tasks, the average clean metrics after \textsc{LockStep} change
by less than $2\%$ relative to the undefended models, and two metrics
increase slightly. The only significant decrease occurs for EM on CM with
the LLM trigger, where EM decreases by $3.2\%$; per-trigger results are
available in our replication package~\cite{artifact}. \textsc{LockStep}
also lowers FTR on all three tasks.

The baselines show larger degradation on some clean metrics. KillBadCode,
which removes about one quarter of the CS training data, lowers smoothed
BLEU-4 on CS by $15.4\%$. OptiSS removes $15\%$ of the training data and
lowers EM on CR and CM by approximately $6$--$7\%$. These decreases are
significant for all three trigger types.

\vspace{1mm}
\noindent\fbox{\parbox{0.99\linewidth}{\textbf{Answer to RQ2.}
The higher detection recall of \textsc{LockStep} translates into substantially
stronger backdoor mitigation: after retraining CodeT5+ on the cleaned data,
the average ASR falls from above $92\%$ to below $2\%$ in eight of the nine
settings and is significantly reduced in all nine. At the same time,
\textsc{LockStep} largely preserves clean task performance, whereas the two
baselines retain substantially higher ASR.}}

\subsection{RQ3: Cross-model Transfer}
\label{sec:eval-rq3}

\noindent\textbf{Setup}.
We keep CodeT5+ as the recording model, so \textsc{LockStep} removes the same
training samples as in RQ2. We then use StarCoderBase-1B
(Section~\ref{sec:eval-models}) as a different deployed model. For each of the
90 poisoned training sets, we fine-tune StarCoderBase-1B on the original data
to obtain an undefended model and on the corresponding cleaned data to obtain
the defended models, using the same random seeds. We evaluate ASR, FTR, and
clean task performance as in RQ2.

\noindent\textbf{Results}.
Table~\ref{tab:rq3-asr} reports the ASR of StarCoderBase-1B, while
Table~\ref{tab:rq3-clean} (right) reports its clean performance and FTR.
We use the same paired statistical analysis as in RQ2.

We first examine the undefended models to establish that the poisoned data
also implants a backdoor in StarCoderBase-1B. The attack remains effective,
although its strength differs from that on CodeT5+. Without defense, the
average ASR ranges from $45.6\%$ to $94.9\%$ in eight of the nine settings;
the remaining setting, CS with the LLM trigger, has an average ASR of
$20.9\%$.

The data cleaned by \textsc{LockStep} using CodeT5+ also substantially
mitigates the backdoor in StarCoderBase-1B. \textsc{LockStep} achieves the
lowest average ASR among the three defenses in all nine settings. After
\textsc{LockStep}, the average ASR is at most $1.8\%$ in seven of the nine
settings. The two exceptions are CM with the fixed and grammar triggers,
where 2.7 and 3.9 poisoned samples remain on average and the resulting ASRs
are $5.6\%$ and $27.3\%$, respectively. These values are still substantially
lower than those after OptiSS ($48.8\%$ and $61.0\%$) and KillBadCode
($47.2\%$ and $62.0\%$). The reduction is significant in all nine settings ($p = 0.002$--$0.014$).

The two baselines retain substantially more of the backdoor.
KillBadCode does not significantly reduce ASR in any setting. On CR with the
LLM trigger, its average ASR is higher than that of the undefended model
($88.5\%$ vs.\ $77.9\%$). In this setting, KillBadCode removes none of the
nine poisoned samples but about $1.5\%$ of the clean samples.
OptiSS significantly reduces ASR in only two settings: CS with the fixed trigger
and CR with the grammar trigger. On CM, neither baseline has
a noticeable effect: for all three triggers, their ASR is within 4.6
percentage points of the undefended ASR.

Notably, the attack strength itself differs between CodeT5+
and StarCoderBase-1B, yet the samples identified from the training dynamics
of CodeT5+ remain effective targets for sanitization. This suggests that
\textsc{LockStep} is not merely identifying samples whose poisoning effect is
specific to the recording model: in the CodeT5+-to-StarCoderBase-1B setting
studied here, the suspicious samples identified through CodeT5+ retain
security relevance for a different model architecture.

\textsc{LockStep} also largely preserves the clean performance of
StarCoderBase-1B (Table~\ref{tab:rq3-clean}, right). Its average clean metrics
change by less than $2\%$ on every task, and only EM on CM with the grammar
trigger decreases significantly, by $2.9\%$. \textsc{LockStep} also lowers
FTR on all three tasks. The baselines show larger degradation on some clean
metrics: KillBadCode lowers smoothed BLEU-4 on CS by $14.1\%$, while OptiSS
lowers EM on CR by $4.5\%$.

\vspace{1mm}
\noindent\fbox{\parbox{0.95\linewidth}{\textbf{Answer to RQ3.}
Samples detected using CodeT5+ also transfer to a different deployed
architecture, StarCoderBase-1B. Training StarCoderBase-1B on the data cleaned
by \textsc{LockStep} reduces its average ASR to below $2\%$ in seven of the
nine settings and significantly reduces ASR in all nine, while largely
preserving clean performance. These results show that, for the
CodeT5+-to-StarCoderBase-1B setting studied here, the recording and deployed
models need not be identical.}}

\section{Discussion}
\label{sec:discussion}
\subsection{Sensitivity Analysis of \textsc{LockStep}}
\label{sec:disc-sensitivity}

The variability gate and the epochs used by the score are motivated by the
analysis in Section~\ref{sec:motivation}, which uses the same 90 runs as the
evaluation, while the removal budget is chosen by the defender. We therefore
examine how sensitive the RQ1 results are to these design choices. Starting
from the main configuration, we vary one choice at a time and recompute recall
over the same 90 CodeT5+ runs (Table~\ref{tab:rq3-ablation}).
\begin{table}[h]
\centering
\caption{Recall (\%) of \textsc{LockStep} on CodeT5+ when one setting of the
main configuration (Main: P80 gate, 100 removed samples, step $\times$ lock
score) is changed. var.: variability alone without a gate; step, lock: one term
alone; lock@$p_5$: the lock term on $p_5$ instead of $p_4$.}
\label{tab:rq3-ablation}
\vspace{-4mm}
\footnotesize
\setlength{\tabcolsep}{2.5pt}
\renewcommand{\arraystretch}{0.88}
\begin{tabular*}{\linewidth}{@{\extracolsep{\fill}}l r rrrr rrr rrrr}
\toprule
 & & \multicolumn{4}{c}{Gate} & \multicolumn{3}{c}{Budget} & \multicolumn{4}{c}{Score} \\
\cmidrule(lr){3-6}\cmidrule(lr){7-9}\cmidrule(lr){10-13}
Task & Main & none & P70 & P90 & P95 & 50 & 200 & 500 & var. & step & lock & lock@$p_5$ \\
\midrule
CS & \textbf{88.5} & 86.7 & 89.3 & 84.4 & 76.3 & 74.1 & 91.9 & 92.6 & 53.0 & 66.7 & 83.3 & 82.2 \\
CR & \textbf{90.0} & 89.3 & 89.6 & 90.7 & 91.5 & 89.3 & 91.5 & 92.6 & 100.0 & 89.3 & 91.9 & 93.7 \\
CM & \textbf{64.8} & 63.7 & 71.1 & 56.7 & 47.0 & 53.0 & 67.8 & 68.9 & 19.3 & 49.6 & 64.1 & 0.0 \\
\midrule
All & \textbf{81.1} & 79.9 & 83.3 & 77.3 & 71.6 & 72.1 & 83.7 & 84.7 & 57.4 & 68.5 & 79.8 & 58.6 \\
\bottomrule
\end{tabular*}
\vspace{-3mm}
\end{table}

\textbf{The variability gate mainly serves as a screening step.}
Removing the gate entirely, or varying it from the 70th to the 90th
percentile, yields an overall recall of 77.3--83.3\%, compared with 81.1\% for
the main configuration. A stricter gate is more harmful, especially on CM:
at the 95th percentile, recall drops to 47.0\%. Because fewer poisoned samples on
CM have high variability (Section~\ref{sec:obs-var}).
The 70th-percentile gate achieves slightly higher recall than the main 80th-percentile setting, showing that the main configuration is not tuned to maximize recall on these runs. Removing the gate altogether lowers overall recall by
only 1.2 percentage points. Thus, variability is useful for narrowing the
candidate set, but most of LockStep's discrimination comes from the subsequent
curve-shape ranking.

\textbf{The removal budget exhibits diminishing returns.}
Increasing the budget from 50 to 100 samples raises overall recall from
72.1\% to 81.1\%. Increasing it further to 200 and 500 samples yields only
83.7\% and 84.7\% recall, respectively. Thus, most of the gain is obtained by
the time 1\% of the training data is removed. Larger budgets
recover relatively few additional poisoned samples while discarding
proportionally more clean data. The 1\% budget should therefore be viewed as
a practical operating point rather than a uniquely optimal setting.

\textbf{When the learning curve is observed matters more than the exact score composition.}
Within the candidate set, the lock term alone reaches 79.8\%
overall recall, while the step term alone reaches 68.5\%. Combining them
improves overall recall by only 1.3 percentage points over the lock term
alone, although the gain is larger on CS (5.2 points) and the combination
reduces recall on CR by 1.9 points. This suggests that early convergence is
the stronger individual signal, while the step term provides additional
separation in some settings.

The choice of observation epoch has a larger effect. Reading the lock term at
$p_5$ instead of $p_4$ lowers its recall from 79.8\% to 58.6\% overall and from
64.1\% to 0.0\% on CM. As observed in Section~\ref{sec:obs-shape},
high-variability clean samples on CM continue to rise in the fifth epoch and
catch up with the poisoned samples, so the two groups are no longer separated.
These epochs refer to the recording run, which the defender configures
independently of the deployed model (Section~\ref{sec:approach-small}).

\subsection{Implications}
\label{sec:disc-implications}

\textbf{For model developers.} Low-rate poisoning is a practical threat to NCMs
fine-tuned on collected code: nine poisoned samples out of 10,000 implant a
backdoor on all three tasks with all three types of triggers (Finding~1).
The two existing defenses that we evaluate leave a high ASR at this rate (RQ2), so developers cannot rely on them alone. \textsc{LockStep} can be added to an existing
fine-tuning workflow: it reads the probabilities from a normal training run,
needs no clean data or poison labels, and removes only $1\%$ of the training
data with little effect on clean performance (RQ2). Since a small surrogate can
record the learning curves (RQ3), its extra cost is one training run of a small
model, independent of the size of the deployed model.


\noindent\textbf{For researchers.} First, backdoor defenses for NCMs should also be
evaluated at low poisoning rates, at which the static signals they rely on are
weak (RQ1). Second, how the model learns a sample is a useful signal for
detection, but it should be read from the shape of the learning curve rather
than from summary statistics such as confidence and variability
(Section~\ref{sec:obs-var}). Third, defenses should be evaluated by the ASR after retraining and not only by detection, since the ASR tracks the number of poisoned samples left (Section 6.2).

\subsection{Threats to Validity}
\label{sec:threats}

\textbf{Internal validity.} The gate and the epochs of the score come from an
analysis of the same 90 runs on which \textsc{LockStep} is evaluated, so the
detection results may be optimistic. We use one configuration for all
settings, and it is not the best one on these runs
(Section~\ref{sec:disc-sensitivity}). The results on StarCoderBase-1B do not
totally remove this threat, because its training data is cleaned with the same CodeT5+ runs. For the baselines, we use the default settings of KillBadCode and the configuration of OptiSS that Le et al.~\cite{le2025signature} find best at low poisoning rates (Section~\ref{sec:eval-defenses}).

\noindent\textbf{External validity.} We evaluate one poisoning rate, $0.09\%$, which is the setting that \textsc{LockStep} targets; defenses for rates of $1\%$ or more
are studied in prior work~\cite{sun2025show, sun2025eliminating,
yang2026defending}. Our tasks take code as input, so text-to-code generation is not
covered. The learning curves are recorded with CodeT5+~220M for five epochs
with a batch size of 1 on 10,000 samples per task; with another recording
configuration, the epochs of the score may have to be chosen again. Each task
uses one target that replaces the whole output, as in Wang et
al.~\cite{wang2025backdoors}; attacks that insert a payload into an otherwise
correct output~\cite{schuster2021you, aghakhani2024trojanpuzzle} and
attacks designed against \textsc{LockStep} are not evaluated.

\noindent\textbf{Construct and conclusion validity.} Following Wang et
al.~\cite{wang2025backdoors}, a prediction counts as the target if it contains
the target after lowercasing and removing whitespace, and this rule is applied
in the same way to all defenses. We compare the ten paired runs of each setting
with the Wilcoxon signed-rank test. With Holm's correction~\cite{holm1979simple} on each model, all reductions of the ASR after \textsc{LockStep} remain significant, and its two significant decreases in clean metrics are no longer significant.

\section{Conclusions}
\label{sec:conclusion}

We study low-rate backdoor poisoning in NCMs and show that poisoning only
$0.09\%$ of the training data achieves an average ASR above $92\%$ across
three code-generation tasks and three trigger types. At this poisoning rate,
existing static signals and standard training-dynamics statistics do not
reliably separate poisoned from clean samples. We instead find that poisoned
samples follow a consistent learning curve: their probability rises sharply
in the first two epochs and approaches 1 by the fourth epoch.
Based on this observation, we propose \textsc{LockStep}, which detects
poisoned samples from the shape of their learning curves without clean
reference data or poison labels. By removing $1\%$ of the training data,
\textsc{LockStep} detects $88.5\%$, $90.0\%$, and $64.8\%$ of poisoned
samples on code summarization, code repair, and code completion,
respectively, outperforming both baselines in every setting. Retraining on the cleaned data reduces the average ASR to below
$2\%$ in eight of nine settings on CodeT5+ and seven of nine settings on
StarCoderBase-1B, while largely preserving clean performance. These results
show that how a model learns a sample provides a useful signal for detecting
low-rate poisoning.
Future work will reduce sensitivity to sample order during recording and
extend \textsc{LockStep} to text-to-code generation and additional attack
settings.


\section*{Data Availability}
The replication package is available online~\cite{artifact}.

\bibliographystyle{ACM-Reference-Format}
\bibliography{refs1}


\end{document}